\documentclass[aps,prapplied,reprint,amsmath,amssymb,longbibliography]{revtex4-2}
\usepackage[T1]{fontenc}
\usepackage{graphicx}
\usepackage{xcolor}
\usepackage{booktabs}
\usepackage{hyperref}
\usepackage{orcidlink}
\graphicspath{{figures/}}

\newcommand{\fL}{f_{\rm L}}
\newcommand{\Om}{\Omega}
\newcommand{\Tr}{\mathrm{Tr}}
\newcommand{\ep}{\boldsymbol{\varepsilon}}
\newcommand{\eo}{\mathbf{e}}
\newcommand{\rtHz}{\sqrt{\mathrm{Hz}}}
\newcommand{\sixj}[6]{\begin{Bmatrix}#1&#2&#3\\#4&#5&#6\end{Bmatrix}}
\newcommand{\dred}{|\langle J'\|D\|J\rangle|^2}

\begin{document}

\title{Ground-state quantum beats at four times the Larmor frequency in spectrally filtered
laser-induced fluorescence of $^{87}$Rb: a model evaluation of their potential for magnetometry}

\author{Daniela Jermacane\,\orcidlink{0009-0001-2974-9889}}
\author{Arturs Mozers\,\orcidlink{0000-0002-3311-5416}}
\email{Contact author: arturs.mozers@lu.lv}
\author{Florian Gahbauer\,\orcidlink{0000-0002-7126-2513}}
\author{Marcis Auzinsh\,\orcidlink{0000-0002-4904-5766}}
\affiliation{Laser Centre, University of Latvia, Faculty of Physics and Mathematics, Jelgavas Street 3, Riga, LV-1004, Latvia} 

\date{\today}

\begin{abstract}
The coherence between the magnetic sublevels $m=-2$ and $m=+2$ of the $F=2$ ground-state level of
$^{87}$Rb, the hexadecapole moment, gives rise to ground-state quantum beats at four times the Larmor
frequency that are free of the heading error caused by the nonlinear Zeeman effect. Optical rotation shows it only when the probe
is strong enough to act on the same atom twice. We study its detection in fluorescence, which
involves two photons and can show the hexadecapole at first order in the probe intensity.
From angular momentum considerations alone, on the D$_1$ line this signal appears in the
fluorescence into one ground-state hyperfine level, but vanishes identically when the fluorescence
into both hyperfine levels is detected together. We recover the known result that a spectral filter
is needed, and find that it holds only for a weak probe: with a strong probe part of the signal
remains in the total fluorescence. With a
numerical model tested against optical rotation signals measured in the same cell, we predict the
magnetic-field sensitivity for various transitions and experimental conditions. In the filtered
fluorescence the hexadecapole signal is nearly half the quadrupole signal, against 4\,\% in optical
rotation. Although only a small fraction of the fluorescence is collected, the predicted sensitivity
is close to that of optical rotation: with an ideal filter the bound is 1.2 to 2.8 times that of the
rotation, and with a realistic detection unit 2.4 to 7 times. In the model the fluorescence becomes the
more sensitive of the two when the beams are widened, which has not been tested. Fluorescence detection is
thus a viable alternative for reading out the hexadecapole.
\end{abstract}

\keywords{quantum beats, hexadecapole moment, atomic polarization moments, laser-induced fluorescence,
rubidium, optical magnetometry}

\maketitle

\section{Introduction}\label{sec:intro}

Linearly polarized light that pumps an atomic vapor leaves the ground state anisotropic: the
populations of the magnetic sublevels become unequal, and their wave functions acquire definite phase
relationships, or coherences~\cite{Happer:1972,Auzinsh:2010}. The state of such an ensemble is
conveniently described by its polarization moments, the multipole components of the density matrix:
the orientation of rank one, the alignment or quadrupole moment of rank two, and so on up to rank
$2F$ for a level of total angular momentum $F$~\cite{Omont:1977,Blum:2012}. The optical properties
of the vapor follow these moments, so that light transmitted or scattered by the atoms reports on
them. The destruction or evolution of such coherences in external magnetic~\cite{Budker:2002,Alexandrov:2005}
or electric~\cite{Auzinsh:2006,Auzinsh:2007} fields is the basis of sensitive measurements of these
fields, an early form of what is now called quantum sensing~\cite{Degen:2017,Budker:2007}.

Atomic magnetometers based on the evolution of coherences in a magnetic field are among the most
sensitive magnetometers in operation~\cite{Budker:2007,Kominis:2003,Dang:2010}. However, the energies of the magnetic sublevels of an
alkali atom are nonlinear functions of the magnetic field~\cite{Breit:1931,Steck:Rb87}. In the $F=2$ ground-state level of
$^{87}$Rb the energy of the sublevel $m$ contains, besides the term proportional to $mB$, a term
that is to lowest order proportional to $(4-m^2)B^2$. It shifts the sublevels $m=0,\pm1$ and
vanishes for $m=\pm2$. Because of this term the coherences between sublevels with $\Delta m=2$, which linearly polarized
light creates, do not all precess at twice the Larmor frequency $\fL$: the pairs that include the
sublevel $m=0$ are displaced from $2\fL$ by $\pm\delta$, with $\delta=14$\,Hz at $22.4\,\mu$T~\cite{Acosta:2006,Jensen:2009};
the companion paper gives the details~\cite{Mozers:prep}. A magnetometer that does not resolve this
splitting measures an average frequency whose value is set by the relative amplitudes of these coherences.
With purely linear polarization the two displaced coherences have equal amplitude, and only the shape
of the resonance suffers. Circularly polarized pump light, used on purpose in orientation-based magnetometers and present as
an imperfection otherwise, makes them unequal to a degree that depends on the angle
between the propagation direction of that light and the magnetic field. The measured field then depends on the orientation of the sensor although the
magnitude of the field is the same, which is known as
heading error~\cite{Seltzer:2007,Bao:2018,Oelsner:2019,Lee:2021,Zhang:2023,Kiehl:2024}. A vector light shift, which
acts like a small magnetic field along the propagation direction of the light, adds a further error of this kind~\cite{CohenTannoudji:1972,Oelsner:2019}.

The coherence
between the sublevels $m=-2$ and $m=+2$, the hexadecapole moment of the ground state, is different.
It is the only coherence with $\Delta m=4$ in this level, so that no average over several frequencies arises, and the energies of its two sublevels are exactly linear in the
magnetic field~\cite{Steck:Rb87,Okunevich:2001}, so that its frequency is strictly proportional to the field,
whatever the orientation of the sensor. It is therefore not subject to the heading error caused by the nonlinear Zeeman
effect~\cite{Alexandrov:1997,Alexandrov:1997b}. Optical rotation signals derived from this coherence
oscillate at four times the Larmor frequency and were pointed out as a way to avoid this
error~\cite{Yashchuk:2003}. The method was demonstrated in optical rotation by Acosta
\textit{et al.}~\cite{Acosta:2008}, who suggested that detecting fluorescence could improve the
signal-to-noise ratio.

There is a simple reason to expect more of fluorescence. The rotation and the absorption of a weak
probe are of first order in the light intensity: the dipole operator acts twice, and two operators of
rank one form a tensor of rank two at most. These signals therefore respond to ground-state
polarization moments up to the quadrupole. The hexadecapole, of rank four, appears in them only at
second order in the intensity, when the probe is strong enough to act on the same atom twice~\cite{Yashchuk:2003,Acosta:2008}.
Fluorescence involves two photons, the absorbed one and the emitted one, and can respond to the
hexadecapole already at first order in the probe intensity, through the alignment of the
excited state~\cite{Okunevich:2001}.

Quantum beats of a ground state in fluorescence excited by a weak
probe were described for optically depopulated diatomic molecules by Auzinsh \textit{et al.}~\cite{Auzinsh:1986},
who observed them at twice the Larmor frequency and predicted them at four times that frequency for the hexadecapole. The hexadecapole signal should therefore be a much larger
fraction of the total signal in fluorescence than in optical rotation. Whether this advantage
survives the small fraction of the fluorescence that a detector collects, and under which conditions
it exists at all, is the subject of this paper. The detection of the hexadecapole in fluorescence was analyzed by
Okunevich~\cite{Okunevich:2001}, for a hexadecapole produced by a radio-frequency four-quantum
transition. He showed that on the D$_1$ line the signal cancels in the total fluorescence, proposed to
select one hyperfine component with a filter cell of $^{85}$Rb, and estimated the signal on the D$_2$
line. We re-derive these results in the language of polarization moments, show that the cancellation
holds only at first order in the probe intensity, and, for a hexadecapole produced optically, give the
signals and the magnetic-field sensitivity from a model tested against measured optical rotation. We also make concrete
proposals for the realization of fluorescence detection. 
\section{Theory}\label{sec:theory}
\subsection{System and notation}\label{sec:system}
\begin{figure*}[htbp]
\centering\includegraphics[width=\textwidth]{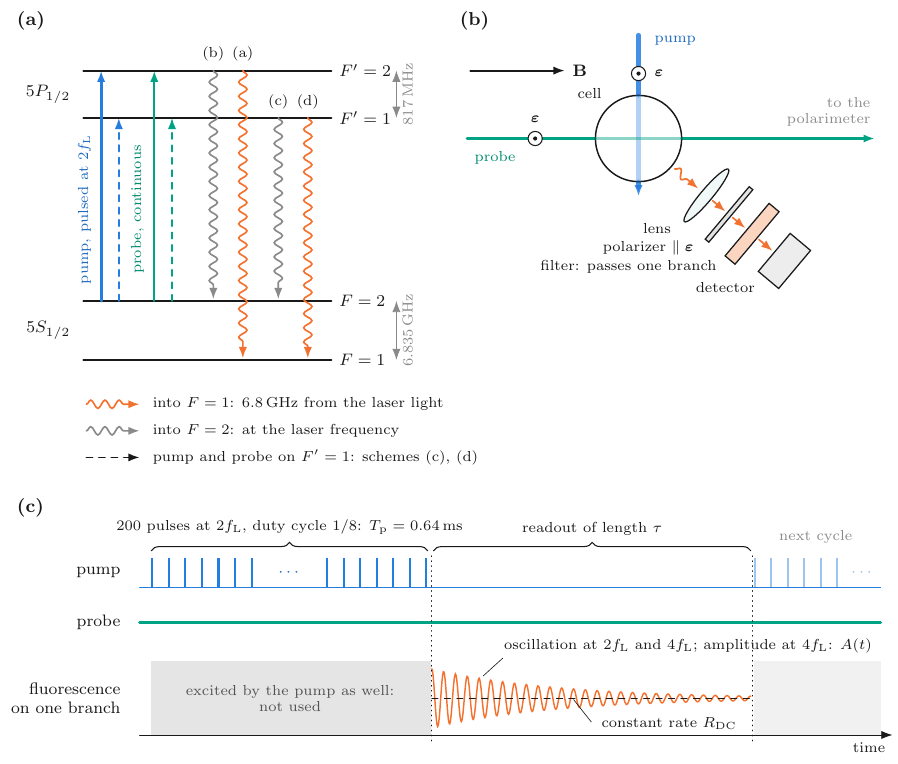}
\caption{(a) The D$_1$ line of $^{87}$Rb with the pump, the probe and the two branches of the
fluorescence from each excited level (wavy arrows). 
(b) Geometry of the model, seen from above the plane of the two beams. 
(c) Schematic illustration of one cycle of pumping and readout. 
}
\label{fig:scheme}
\end{figure*}

Figure~\ref{fig:scheme}(a) shows the scheme of pump, probe, and fluorescence transitions on the $^{87}$Rb (nuclear spin $I=3/2$) D$_1$ line. 
The projectors on the hyperfine levels $F$ of the ground state and $F'$ of the excited state are denoted by $P_F$ and $P_{F'}$, respectively. The atoms interact with polarized light whose polarization vector $\ep$ has the spherical components $\varepsilon_{\pm1}=\mp(\varepsilon_x\pm i\varepsilon_y)/\sqrt2$, $\varepsilon_0=\varepsilon_z$; we write $\ep$ for the polarization of the probe beam and $\eo$ for that of the detected fluorescence, with components $e_q$ defined in the same way.
The part $\mathbf{D}$ of the electric dipole operator that raises an atom from the ground state to the excited state enters through the scalar product
\begin{equation}
    \mathbf D\cdot\ep=\sum_qD^q\varepsilon_{q}.
\end{equation}
Here and below an upper index denotes a contravariant component, $A^q=(-1)^qA_{-q}$ for a vector and
$A^{KQ}=(-1)^QA^K_{-Q}$ for a tensor of rank $K$ \cite{Varshalovich:1988}; with it the sums over components
carry no phase factors.
Throughout, $F_g$ denotes the ground-state level on which the pump and the probe act, $F'$ the
excited level and $F$ the ground-state level in which the fluorescence ends; $F$ can differ from $F_g$.
The letters in Fig.~\ref{fig:scheme}(a) label the options for detecting individual fluorescence transitions, which we will examine:  pump and probe on $F_g=2\to F'=2$
(solid arrows) with the branch into $F=1$ (a) or $F=2$ detected (b); pump and probe on
$F_g=2\to F'=1$ (dashed arrows) with the branch into $F=2$ detected (c) or the branch into $F=1$ detected (d). Figure~\ref{fig:scheme}(b) shows the configuration of a possible magnetometer, which is modeled here. The pump and probe beams are linearly polarized parallel to each other and perpendicular to the magnetic field. The probe beam travels along the magnetic field and the pump beam across it. The fluorescence light passes through a narrow-band optical filter implemented by an additional vapor cell to allow observation of fluorescence from a specific hyperfine transition. Although fluorescence is the focus of this study, the optical rotation of the probe beam was also measured with a polarimeter in order to compare the sensitivities of the techniques, and to compare the model with measurements made in the laboratory. Figure~\ref{fig:scheme}(c) schematically shows the intensity of the pump pulses and of the continuous probe versus time as well as the detection window. The pump beam is pulsed 200 times at twice the Larmor frequency ($2\fL$) with a duty cycle of 1/8. Probe-beam-induced fluorescence is detected during the readout window as a free induction decay (FID). The fluorescence is expected to have components that oscillate at $2\fL$ and $4\fL$, corresponding to $\Delta m=2$ and $\Delta m=4$ ground-state coherences, respectively. Variations on the pump scheme could include a sequence of phase-reversed pulses to suppress the $\Delta m=2$ coherences~\cite{Acosta:2008}, but the experience from the optical rotation measurements suggests that the $2\fL$ and $4\fL$ signals can be separated by fitting. Another option is to pump without interruption and to detect the fluorescence in the time between the pulses (Sec.~\ref{sec:cw}). 

A static magnetic field $\mathbf{B}$ along the $z$ axis defines the quantization axis. We expand the density matrix of one ground level in polarization (multipole) moments:

\begin{equation}
\begin{aligned}
\rho_g&=\sum_{\kappa=0}^{2F_g}\sum_{q=-\kappa}^{\kappa}\rho^{\kappa q}\,T^\kappa_q,\\
T^\kappa_q&=\sum_{m,m'}(-1)^{F_g-m}\sqrt{2\kappa+1}\\
&\quad\times\begin{pmatrix}F_g&\kappa&F_g\\-m&q&m'\end{pmatrix}|F_g\,m\rangle\langle F_g\,m'| ,
\end{aligned}
\label{eq:moments}
\end{equation}
using the Wigner 3j symbols with the operators $T^\kappa_q$ orthonormal, $\Tr(T^{\kappa\dagger}_qT^{\kappa'}_{q'})=
\delta_{\kappa\kappa'}\delta_{qq'}$, so that $\rho^{\kappa q}=\Tr(T^{\kappa\dagger}_q\rho_g)$. This expansion in irreducible tensor operators is the standard
description of optically pumped atoms \cite{Happer:1972,Omont:1977,Blum:2012,Auzinsh:2010}; for the
$3j$ and $6j$ symbols, the Clebsch--Gordan coefficients and the identities between them we follow
Ref.~\cite{Varshalovich:1988}. The moment of rank $\kappa=2$ is the quadrupole (alignment), the
moment of rank $\kappa=4$ the hexadecapole; the latter exists only in $F_g=2$. In the field a
component $q$ precesses as $e^{-iq\Om_Lt}$ with the Larmor frequency $\Om_L=2\pi\fL$, so that the
components $q=\pm2$ ($\Delta m=\pm2$) appear in any signal at $2\fL$ and the components $q=\pm4$ ($\Delta m=\pm4$) at $4\fL$. Because a
moment of rank $\kappa$ has components $|q|\le\kappa$, a signal at $4\fL$
can only come from the hexadecapole.

\subsection{Fluorescence excited by a weak probe}\label{sec:firstorder}
A probe beam of polarization $\ep$ is resonant with $F_g\to F'$. To first order in its intensity,
the probe prepares an excited state density matrix $\rho_e$ from the ground state density matrix $\rho_g$ as the pump has
left it~\cite{Happer:1972,Omont:1977}:
\begin{equation}
\rho_e\;\propto\;V\rho_gV^\dagger,\qquad V=P_{F'}\,(\mathbf D\cdot\ep)\,P_{F_g}.
\label{eq:excite}
\end{equation}
The changes that the probe itself makes to the ground state enter the fluorescence only at second
order in its intensity.
We assume in this calculation that the decay of the excited state is faster than any other relevant process. This approximation holds, because the lifetime of the excited state is 27.7\,ns, during which the excited level  precesses by about 0.01\,rad in our magnetic field of 22.4\,$\mu$T, whereas the fastest modulation of the ground state is $4\fL=626$\,kHz. Also, for a weak probe, the absorption rate is much slower than the spontaneous decay rate.
The numerical model of Sec.~\ref{sec:num} does not make this approximation.

An atom in the level $F'$ can decay to either ground level. The rate at which it emits photons of
polarization $\eo$ on the branch $F'\to F$ is proportional to $\Tr(\rho_eW_F)$ with the emission
operator~\cite{Auzinsh:2010}
\begin{equation}
W_F(\eo)=P_{F'}\,(\mathbf D\cdot\eo)\,P_F\,(\mathbf D\cdot\eo)^\dagger\,P_{F'} .
\label{eq:WF}
\end{equation}
The two branches differ in frequency by the ground-state hyperfine splitting and can be separated
by a spectral filter; we call the branch that the filter passes the \emph{selected} branch. For the signal at $4\fL$ it is this hyperfine structure of the fluorescence that has
to be resolved, not the hyperfine structure in the excitation (Sec.~\ref{sec:sumrule}). The intensity detected on one branch is therefore a linear function of the
ground-state polarization moments,
\begin{equation}
\begin{aligned}
I_F(\eo)&\;\propto\;\Tr\!\big(\rho_g\,O_F\big)=\sum_{\kappa q}c^\kappa_q(F)\,\rho^{\kappa q},\\
O_F&=V^\dagger W_F V,\qquad c^\kappa_q(F)=\Tr\!\big(O_F\,T^\kappa_q\big).
\end{aligned}
\label{eq:coef}
\end{equation}
A detector without polarizer that looks along a direction $\hat{\mathbf n}$ records the sum over two
polarizations perpendicular to $\hat{\mathbf n}$.

Which moments can appear in the absorption or fluorescence signals follows from counting ranks. The dipole operator $\mathbf D$ is a vector operator, that is a tensor
operator of rank~1, and the probe acts through its component $\mathbf D\cdot\ep$. The emission operator contains the polarization of the detected light twice and
decomposes into parts of rank $K=0,1,2$ acting inside the level $F'$ (Sec.~\ref{sec:emission}; we write
$K$, $Q$ for the rank and the component of tensors of the excited level and of the light, and $\kappa$, $q$
for those of the ground level):
dipole radiation shows the population, the orientation and the alignment of the emitting level and
no moment of higher rank \cite{Dyakonov:1965,Fano:1973}. The
observation operator $O_F$ therefore contains ranks $\kappa\le K+2$. The scalar part of $W_F$ gives
$V^\dagger V$, the absorption operator, which has $\kappa\le2$: this is the reason why absorption and
optical rotation that are linear in the probe intensity never show the hexadecapole. \emph{The
hexadecapole coefficients $c^4_q$ come from the rank-2 part of the emission operator alone}, that is
from the alignment of the excited level.

\subsection{The emission operator in irreducible form}\label{sec:emission}
We expand the emission operator in the irreducible tensor operators $T^K_Q(F')$ of the excited
level, defined as in Eq.~(\ref{eq:moments}). The polarization of the detected light enters through
the tensors
\begin{equation}
\Phi^K_Q(\eo)=\sum_{q_1q_2}\langle1\,q_1\,1\,q_2|K\,Q\rangle\;e_{q_1}\,(e^*)_{q_2},\qquad K=0,1,2,
\label{eq:phi}
\end{equation}
where $(e^*)_q$ are the spherical components of the complex-conjugate vector. $\Phi^0_0=-1/\sqrt3$ for
a unit vector; $\Phi^1_Q$ is proportional to $\eo\times\eo^*$ and vanishes for linear polarization;
$\Phi^2_Q$ is the alignment of the light. With the Wigner--Eckart theorem and the standard expression
of the hyperfine electric-dipole transition matrix elements through the reduced 
electric dipole matrix elements of the fine structure transition $\langle J'\|D\|J\rangle$
\cite{Varshalovich:1988}, the sum over the magnetic sublevels of the final level gives
\begin{equation}
W_F(\eo)=\sum_{K=0}^{2}w_K(F',F)\sum_{Q}\Phi^{KQ}(\eo)\,T^K_Q(F') ,
\label{eq:Wirr}
\end{equation}
\begin{equation}
\begin{aligned}
w_K(F',F)&=(-1)^{F'+F}\,(2F'+1)(2F+1)\\
&\quad\times\sixj{J'}{F'}{I}{F}{J}{1}^{\!2}\sixj{1}{1}{K}{F'}{F'}{F}\;\dred .
\end{aligned}
\label{eq:wK}
\end{equation}
The first $6j$ symbol is the line strength of the hyperfine component $F'\to F$; the second says how
much of the rank-$K$ polarization of the level $F'$ is carried by photons of that component. The
weights $w_0$ of the two branches are in the ratio of the branching fractions, $\tfrac12:\tfrac12$
for $F'=2$ and $\tfrac16:\tfrac56$ for $F'=1$ (into $F=1$ and $F=2$).

\subsection{The sum over the two branches}\label{sec:sumrule}
A detector without spectral filter records both branches. The sum of Eq.~(\ref{eq:wK}) over the final
level is a sum over three $6j$ symbols that share the argument $F$, and the Biedenharn--Elliott
identity \cite{Varshalovich:1988} reduces it to a product of two:
\begin{equation}
\begin{aligned}
&\sum_{F}w_K(F',F)=(-1)^{F'+J+I+2J'+K}\,(2F'+1)\\
&\qquad\times\sixj{1}{1}{K}{J'}{J'}{J}\sixj{J'}{J'}{K}{F'}{F'}{I}\;\dred .
\end{aligned}
\label{eq:BE}
\end{equation}
The first 6j symbol contains only electronic quantum numbers: it is the weight with which a level of
angular momentum $J'$ can radiate its rank-$K$ polarization when the final hyperfine levels are not
resolved. From the properties of the 6j symbol, it requires $K\le 2J'$: 
fluorescence that is detected without spectral
resolution shows the polarization of the excited state only up to the rank $2J'$, whether or not the
hyperfine structure is resolved in the excitation, a rule that Ref.~\cite{Auzinsh:2009} states in general.
For $J'=1/2$ this symbol vanishes for $K=2$, because an electronic angular momentum of $1/2$ supports no operator of rank~2:
\begin{equation}
\sum_Fw_2(F',F)=0\qquad\text{on the D$_1$ line, for both }F'.
\label{eq:zero}
\end{equation}
The same follows without any recoupling from the completeness of the ground term, $P_1+P_2=1$ on
$5S_{1/2}$: the sum $W_1+W_2=P_{F'}(\mathbf D\cdot\eo)(\mathbf D\cdot\eo)^\dagger P_{F'}$ contains the
operator $D_iD_j^\dagger$, which acts on the electron alone, and a $J'=1/2$ level supports no operator
of rank~2. With Eqs.~(\ref{eq:Wirr}) and (\ref{eq:BE}) for $K=0$, the sum is
\begin{equation}
W_1(\eo)+W_2(\eo)=\frac{\dred}{3\,(2J'+1)}\,P_{F'}\;+\;\text{(rank 1)},
\label{eq:sumW}
\end{equation}
where the rank-1 term is proportional to $(\eo\times\eo^*)\cdot\mathbf F'$ and is absent for linearly
polarized and for unpolarized detection. Two statements follow:

\emph{(i) At any probe intensity.} Equation~(\ref{eq:sumW}) is a statement about the emission operator
and does not depend on how the excited state was prepared. The total D$_1$ fluorescence has the same
intensity in every direction and no linear polarization, and it measures the population of the
excited level, that is the power absorbed from the probe:
\begin{equation}
I_1+I_2\;\propto\;\Tr(\rho_e).
\label{eq:total}
\end{equation}

\emph{(ii) At first order in the probe intensity.}
In this case $\Tr(\rho_e)\propto\Tr(\rho_gV^\dagger V)$
contains the ranks $\kappa\le2$ only, and
\begin{equation}
c^4_q(1)+c^4_q(2)=0\qquad\text{for every }q,\ \ep\text{ and }\eo .
\label{eq:cancel}
\end{equation}
The ground-state hexadecapole moment of the angular momentum distribution of an atom 
does not appear in the total D$_1$ fluorescence excited by a weak probe, whatever the
polarizations, the direction of observation, the excited level, and the way in which the hexadecapole
was made. This holds whether or not the excited-state hyperfine structure is resolved, since
Eq.~(\ref{eq:zero}) holds for each $F'$ separately. For $q=\pm4$ this cancellation was found by
Okunevich \cite{Okunevich:2001}, who concluded that detection on the D$_1$ line requires a filter
that selects one hyperfine component of the fluorescence. Equation~(\ref{eq:cancel}) gives its
reason, Eq.~(\ref{eq:zero}), and shows that the cancellation holds for every component $q$ of the
hexadecapole; that it holds for every polarization and direction of observation is implicit in the
general expression of Ref.~\cite{Okunevich:2001}.

Beyond first order, statement (i) still holds: the total fluorescence remains isotropic and unpolarized,
and it measures the population of the excited level however that level was excited. Statement (ii) does
not, and the reason lies in the absorption, not in the emission: a probe that pumps or saturates the atoms
makes the absorbed power, and with it the population of the excited level, depend on the hexadecapole moment. This is the
process of second order in the probe intensity through which optical rotation detects the hexadecapole, and the unfiltered
fluorescence then shows it as well: according to Eq.~(\ref{eq:total}) as a modulation of the total
intensity equal to the modulation of the absorption. The conclusion of Ref.~\cite{Okunevich:2001}
therefore holds for a weak probe only. Section~\ref{sec:trace} gives the size of the hexadecapole signal that remains in the unfiltered fluorescence.

\subsection{One branch}\label{sec:onebranch}
Equation~(\ref{eq:zero}) says that the two branches carry the alignment of the excited level with
equal weights of opposite sign, $w_2(F',1)=-w_2(F',2)$. Each branch alone therefore carries the
hexadecapole in full:
\begin{equation}
c^4_q(1)=-\,c^4_q(2)\neq0 .
\end{equation}
Because the ground-state hexadecapole ($\kappa=4$) affects only the alignment ($K=2$) of the excited level, and because the three tensors involved (two dipole
operators and the alignment of the excited level) can be coupled to rank~4 in one way only, the
coefficient factorizes:
\begin{equation}
c^4_q(F)=-\sqrt{35}\;w_2(F',F)\;u(F',F_g)\;G^4_q(\eo,\ep),
\label{eq:c4}
\end{equation}
\begin{equation}
\begin{aligned}
u(F',F_g)&=(2F'+1)(2F_g+1)\sixj{J'}{F'}{I}{F_g}{J}{1}^{\!2}\\
&\quad\times\sixj{1}{2}{3}{F'}{F_g}{F'}\sixj{1}{3}{4}{F_g}{F_g}{F'}\;\dred,
\end{aligned}
\label{eq:u}
\end{equation}
\begin{equation}
G^4_q(\eo,\ep)=\sum_{QQ'}\langle2\,Q\,2\,Q'|4\,q\rangle\;\Phi^2_Q(\eo)\,\Phi^2_{Q'}(\ep).
\label{eq:G}
\end{equation}
The three factors are the emission weight of the branch, the weight with which the probe transfers
the hexadecapole of $F_g$ into alignment of $F'$, and a geometrical factor that contains the
polarizations of the probe beam and of the detected fluorescence and nothing else. The result is in substance that of Okunevich
\cite{Okunevich:2001}, whose Table~1 it reproduces up to a common factor. We derive it in operator
form, by the standard rules for products of irreducible tensor operators
\cite{Varshalovich:1988,Omont:1977}, because this makes the sum rule of Sec.~\ref{sec:sumrule} and its
limits evident, and give it here for the convenience of the reader.

We have verified Eqs.~(\ref{eq:c4}) to (\ref{eq:G}), together with Eqs.~(\ref{eq:Wirr}) to
(\ref{eq:cancel}), against the matrices of the operators computed numerically for every combination
of the levels and for arbitrary polarizations. Three consequences for an experiment can be read off.

First, the geometry. The signal at $4\fL$ is carried by $q=\pm4$, and $G^4_{\pm4}=
\Phi^2_{\pm2}(\eo)\,\Phi^2_{\pm2}(\ep)$. For linear polarization at an angle $\theta$ to the field and
azimuth $\varphi$ around it, $\Phi^2_{\pm2}=\tfrac12\sin^2\theta\,e^{\pm2i\varphi}$. Both the probe
polarization and the detected polarization must therefore have a component perpendicular to
$\mathbf B$, and the signal is largest, $|G^4_4|=\tfrac14$, when both are perpendicular to it, as in Ref.~\cite{Okunevich:2001}.
Turning the polarizer of the detector by an angle $\varphi$ around the field shifts the phase of the
$4\fL$ signal by $2\varphi$. Two orthogonal polarizations perpendicular to $\mathbf B$ give signals
of opposite sign, so that at first order a detector without polarizer that looks along the field
sees no signal at $4\fL$; a detector without polarizer that looks perpendicular to the field sees the
signal of the one polarization that is perpendicular to the field, together with the shot noise of
both.

Second, the choice of the branch. The hexadecapole coefficient has the same magnitude on both
branches, but the constant part of the fluorescence and its quadrupole part do not
(Table~\ref{tab:coef}). On the branch into $F=1$ the constant part of the
fluorescence is 5.6 times smaller than on the branch into $F=2$, hence the shot noise 2.4 times
smaller, and the signal at $2\fL$ is eight to ten times smaller. It is also the
branch that is 6.8\,GHz away from the probe, and from the pump, which act on $F_g=2$. A filter that
passes this branch removes at the same time the stronger branch and the scattered laser light.

Third, the excited level. For the probe on $F_g=2$ the product $w_2\,u$ has the same magnitude for
$F'=1$ and $F'=2$, so that at first order the two D$_1$ transitions are equivalent for the detection of
the hexadecapole moment.

\begin{table*}[htbp]\centering\small
\caption{First-order coefficients of Eq.~(\ref{eq:coef}) for a probe on $F_g=2\to F'$ that is
linearly polarized perpendicular to $\mathbf B$, detected through a polarizer parallel to the probe's
polarization by a detector that looks perpendicular to the field and to that polarization. Units of $|\langle J'\|D\|J\rangle|^4$. The constant part
is $c^0_0$, the part at $2\fL$ is given by $|c^2_{2}|$ and the part at $4\fL$ by $|c^4_{4}|$,
Eq.~(\ref{eq:c4}).}
\label{tab:coef}
\begin{tabular}{@{}llcccc@{}}
\toprule
probe & detected branch & $c^0_0$ & $|c^2_2|$ & $|c^4_4|$ & $|c^4_4|/|c^2_2|$\\
\midrule
$F'=2$ & $F'\to F=1$ & 0.0047 & 0.0017 & 0.0026 & 1.5\\
$F'=2$ & $F'\to F=2$ & 0.0264 & 0.0176 & 0.0026 & 0.15\\
$F'=1$ & $F'\to F=1$ & 0.0047 & 0.0017 & 0.0026 & 1.5\\
$F'=1$ & $F'\to F=2$ & 0.0264 & 0.0142 & 0.0026 & 0.18\\
$F'=1$ or 2 & both branches & 0.0311 & 0.0159 & 0 & 0\\
\bottomrule
\end{tabular}
\end{table*}

\subsection{The D$_2$ line}\label{sec:d2}
The D$_2$ line was considered by Okunevich \cite{Okunevich:2001}, because on it the cancellation of
Sec.~\ref{sec:sumrule} does not occur: he gave the hexadecapole coefficients of the three excited levels and the
detuning of the laser at which the signal is largest relative to the noise. We review his results in our
notation and add the constant and the quadrupole parts of the signal, which allow the D$_2$ line to be
compared with the selected D$_1$ branch.
On the D$_2$ line the excited state is $5P_{3/2}$, with $J'=3/2$, and the first 6j symbol of Eq.~(\ref{eq:BE}) does
not vanish for $K=2$: the total fluorescence is polarized and can show the hexadecapole without the need for a
filter. Table~\ref{tab:d2} gives the coefficients for a probe on $F_g=2$, in common units, so that equal numbers mean equal signals at equal probe intensity.
Its last column agrees with Table~1 of Ref.~\cite{Okunevich:2001}: the levels $F'=3$ and $F'=1$
contribute to the hexadecapole signal with opposite signs, and $F'=2$ does not contribute, because the
second symbol of Eq.~(\ref{eq:BE}) happens to be zero. The table adds the constant part and the
quadrupole part. The three levels lie inside the Doppler width of 0.5\,GHz, so that a probe excites them
together. We have therefore averaged the coefficients over the Doppler profile as a function of the
detuning of the probe. The hexadecapole signal relative to the shot noise of the detected light,
$|c^4_4|/\sqrt{c^0_0}$, is largest for a probe 180\,MHz below the line $F_g=2\to F'=1$, close to the
170\,MHz of Ref.~\cite{Okunevich:2001}. There it is 2.8 times smaller than on the selected D$_1$ branch,
and the hexadecapole coefficient is 0.72 of the quadrupole coefficient, against 1.5 on the D$_1$
branch. With the probe on the strong line $F_g=2\to F'=3$ this ratio is 0.047, thirty times smaller
than on the D$_1$ branch. At first order the selected D$_1$ branch is therefore the better choice by
a factor of nearly three in the signal relative to the shot noise, before the scattered laser light
is counted, which no filter removes on the D$_2$ line.

\begin{table*}[htbp]\centering\small
\caption{The D$_2$ line against the D$_1$ line, in the geometry of Table~\ref{tab:coef} and in the units of its D$_1$ entries (the reduced matrix element of the D$_2$ line, larger by $\sqrt2$, is included); probe on
$F_g=2\to F'$, both branches detected on D$_2$.}
\label{tab:d2}
\begin{tabular}{@{}llccc@{}}
\toprule
line, excited level & detection & $c^0_0$ & $|c^2_2|$ & $|c^4_4|$\\
\midrule
D$_1$, $F'=1$ or 2 & branch into $F=1$ & 0.0047 & 0.0017 & 0.0026\\
D$_2$, $F'=3$ & total & 0.1287 & 0.0346 & 0.0017\\
D$_2$, $F'=2$ & total & 0.0311 & 0.0159 & 0\\
D$_2$, $F'=1$ & total & 0.0057 & 0.0023 & 0.0025\\
\bottomrule
\end{tabular}
\end{table*}

\section{Numerical model}\label{sec:num}
\subsection{The model}\label{sec:model}
The signal amplitudes are computed with the density-matrix model of our companion paper on the detection
of the hexadecapole in absorption and optical rotation \cite{Mozers:prep}, without any change to the model.
It contains the complete D$_1$ system of $^{87}$Rb, both ground and both excited hyperfine manifolds and accounting for the gradual decoupling of electronic and nuclear spin of an atom in an external magnetic field.
The model code grew out of Mathematica code based on the Atomic Density Matrix package \cite{Rochester:ADM}; that code was translated to Python and developed further.
The pump beam and the probe beam have a Gaussian power density distribution in the beam cross section.
In
a coated cell with a low-density atomic vapor, an atom crosses a beam on a straight line and comes from the unlit volume before and
returns to it afterward. The atoms in each beam are therefore divided into classes of the impact
parameter of that line, which is its smallest distance from the axis of the beam, and into classes
of the velocity along the beam. Along its line an atom sees a Gaussian pulse of light, which the
model replaces by a pulse of constant intensity with the same time integrals of the intensity and
of its square; this follows
the treatment of the transit of atoms through a beam in Ref.~\cite{Auzinsh:2016}, with classes of
impact parameter in place of concentric rings, between which atoms would have to be passed on. The
calculations performed for this paper use two classes of impact parameter for each beam, and the probe beam is
in addition cut into three sections along its path, so that its attenuation is followed.

Every class $i$ is described by its own density matrix $\rho_i$, normalized to unit trace, over the sixteen
magnetic sublevels of the D$_1$ system (eight of the ground state and eight of the excited state). The unlit
volume of the cell is described in the same way by the density matrix $\rho_{\rm r}$ of the reservoir. A class exchanges atoms
only with the reservoir, at the rate $\gamma_i$ at which atoms of thermal velocity cross the beam:
\begin{equation}
\dot\rho_i=\mathcal L_i\,\rho_i-\gamma_i\,(\rho_i-\rho_{\rm r}),\qquad
\dot\rho_{\rm r}=\mathcal L_{\rm r}\,\rho_{\rm r}-\sum_i\gamma_i\,\frac{f_i}{f_{\rm r}}\,(\rho_{\rm r}-\rho_i),
\label{eq:exchange}
\end{equation}
where $\mathcal L$ contains the light, the magnetic field, spontaneous decay and relaxation, and
$f_i$ and $f_{\rm r}$ are the fractions of the atoms of the cell that are in class $i$ and in the
reservoir. These fractions are fixed by the geometry and by the Maxwell distribution and do not
change, because the light does not move atoms: the density of atoms is the same everywhere, and the
unit trace of each density matrix expresses this. What differs from class to class is the
distribution over the two hyperfine levels and their sublevels, and Eq.~(\ref{eq:exchange}) carries
it from the beams into the reservoir and back while it conserves the number of atoms,
$\sum_if_i\Tr\rho_i+f_{\rm r}\Tr\rho_{\rm r}$. Atoms that the pump has moved to $F=1$, for example,
are missing from $F=2$ in the reservoir and then in the probe beam. 

The pump pulses have the
measured shape. Relaxation is described by two rates: a dephasing rate $\gamma_B$ per unit
$|\Delta m|$ for the inhomogeneity of the external magnetic field, and an isotropic rate $\gamma_{\rm wall}$ for
everything that remains when the field is homogeneous. The first is estimated by the measured decay of the
$2\fL$ rotation, the second by the measured recovery of the probe's absorption after the pump is
switched off. We call runs with both rates at these measured values runs \emph{with the relaxation of the experiment}, and runs with $\gamma_B=0$ runs \emph{without the field gradient}. The attenuation of the probe along the cell is included.

The fluorescence is obtained from the excited-state part of the density matrix of the atoms in the
probe beam. With the emission operator normalized so that its sum over both branches and three
orthogonal polarizations is the unit operator on the excited state, $\tilde W_F$, the rate of photons
that reach a detector is
\begin{equation}
R_F(t)=\tfrac32\,\eta\,\Gamma\,N\,\big\langle\Tr\big(\rho_e(t)\,\tilde W_F(\eo)\big)\big\rangle ,
\label{eq:rate}
\end{equation}
where $\Gamma=2\pi\cdot5.75$\,MHz is the decay rate of the excited state, which corresponds to a
lifetime of $1/\Gamma=27.7$\,ns, $N=1.6\times10^{11}$ is the number of $^{87}$Rb atoms in the cell, which
is filled with isotopically enriched $^{87}$Rb
(the density of the saturated vapor at 20\,$^\circ$C, $7.5\times10^{9}$\,cm$^{-3}$, times the volume
of the cell, 21\,cm$^3$), and the brackets denote the average over all atoms of the
cell, $\langle\Tr(\rho_e\tilde W_F)\rangle=\sum_if_i\Tr(\rho_{e,i}\tilde W_F)$ with the fractions
$f_i$ of Eq.~(\ref{eq:exchange}); after the pump train only the classes of the probe beam
contribute. The quantity $\eta$ is the fraction of the emitted photons of the chosen polarization that is detected. We use
$\eta=0.5\,\%$ as a reference value, with an ideal filter, which passes the selected branch completely, and a
detector without noise of its own; in Sec.~\ref{sec:device} both are replaced by realistic components
(a $^{85}$Rb vapor cell as the filter and a photodiode with its amplifier).
Equation~(\ref{eq:rate}) is a read-out; it does not act back on the model.
As a check, the total rate of scattered photons agrees with the rate of photons absorbed from the
probe, computed from its transmission, to within half the optical depth in every run (1.6\,\% at the
conditions of our experiment).

The pulse sequence (Fig.~\ref{fig:scheme}(c)) is that of the rotation experiment: 200 pump pulses at the repetition rate
$2\fL$ with a duty cycle of 1/8, pump and probe on $F_g=2\to F'=2$, a continuous probe of 0.29\,mW,
$\fL=156$\,kHz, which corresponds to a magnetic field of 22.4\,$\mu$T, a little less than half of
the Earth's field. We call this \emph{the configuration of the experiment}. Where a number of the model is given for it without a pump power, the pump power is 8.5\,mW. It is the only configuration
in which the model has been compared with measurements. For the fluorescence we add the two emission
operators of Eq.~(\ref{eq:WF}) for each of the three directions of observation and two polarizations.

\subsection{What the model has been tested against}\label{sec:tests}
The companion paper \cite{Mozers:prep} compares the model with a paraffin-coated cell in the configuration of the
experiment. Table~\ref{tab:tests} lists the outcome, because it determines how much
confidence can be placed in the numerical results of Sec.~\ref{sec:results}. The model reproduces what depends on relaxation: the decay times of the $2\fL$ and
$4\fL$ signals, and the saturation of the $2\fL$ signal with pump power. The amplitudes of the rotation signals, however, are
smaller in the model than in the experiment by factors of 2 to 6, and the model does not reproduce how the hexadecapole depends on the way it is
pumped: in the experiment the $4\fL$ oscillation follows the square of the $2\fL$ oscillation at low pump power,
and a pump train at $4\fL$ makes a hexadecapole that is in phase with the one made by a train at
$2\fL$ and whose relative size falls with pump power, neither of which the model shows. We conclude that the model describes the storage and the
decay of the multipole moments correctly and their creation in the pump beam incorrectly.

\begin{table*}[htbp]\centering\small
\caption{The model against the experiment (companion paper \cite{Mozers:prep}). 2f and
4f denote the amplitudes of the optical rotation at $2\fL$ and $4\fL$ after the pump train.}
\label{tab:tests}
\begin{tabular}{@{}p{5.2cm}p{4.6cm}p{4.6cm}@{}}
\toprule
quantity & experiment & model\\
\midrule
\multicolumn{3}{@{}l}{\emph{Reproduced}}\\
decay times $\tau_2$, $\tau_4$ & 192--261, 155--200\,$\mu$s & 245, 183\,$\mu$s\\
2f against pump power $P$, shape & $\propto P/(P+1.33\,\mathrm{mW})$ & the same within 11\,\% from 0.5 to 8\,mW\\
\midrule
\multicolumn{3}{@{}l}{\emph{Not reproduced}}\\
2f, absolute & 149--503\,$\mu$rad (0.46--7.7\,mW) & 4.6--5.6 times smaller\\
4f, absolute & 2.0--16.7\,$\mu$rad (0.46--7.7\,mW) & 2.1 times smaller at 0.46\,mW, 4.9--5.6 times from 1.9\,mW\\
4f with the train at $4\fL$, relative to the train at $2\fL$ & 0.29--0.36 at 0.5\,mW, falling as $P^{-0.69\pm0.02}$ to 0.046 at 7.7\,mW; in phase ($+2\pm5^\circ$) & 0.07 rising to 0.40; $-50^\circ$ to $-125^\circ$\\
4f after 20 phase-reversed pump pulses, relative to 5 & $0.84\pm0.05$ & 0.97\\
width of the signals against probe detuning, value at $\pm300$\,MHz relative to resonance & 0.64 (2f), 0.80 (4f) & 0.38, 0.41\\
\bottomrule
\end{tabular}
\end{table*}

One further measurement tests the number of photons that the atoms scatter, not a rotation signal. A
photodiode behind a diaphragm of 3\,mm looked at the pump beam through the end window of the cell and
recorded the fluorescence excited by the pump during the pulse train, without a spectral filter. Its
bandwidth of 5\,kHz resolves neither $2\fL$ nor $4\fL$, so this measurement says nothing about the
result of Sec.~\ref{sec:theory}; it gives the scattering rate averaged over the pump pulses. We take
as fluorescence the difference between a trace with the pump on resonance and a trace with the pump
detuned from it. At a pump power of 7\,mW the fluorescence falls by 36--40\,\% within one train
(0.62\,ms), and by $26\pm5$\,\% at 4.6\,mW; in the model it falls by 3\,\% at 7\,mW. The rate of the
fall in the experiment is 13--22 times the model's. In the first 100\,$\mu$s of the train the fluorescence
grows with the pump power $P$ as $P^{0.77\pm0.07}$ and in the last 100\,$\mu$s as $P^{0.55\pm0.07}$;
the model gives $P^{0.52}$ throughout. The absolute scale of the photodiode signal rests on an
estimate of the collected solid angle, and we do not use it. The model therefore does not describe
how the pump depletes the atoms it can excite; this adds to the conclusion above that the model
treats the action of the pump incorrectly. The signals of Secs.~\ref{sec:trace} to \ref{sec:device} are excited by the probe after the train and depend on
the pump only through the polarization of the ensemble of atoms that it leaves behind, which Table~\ref{tab:tests} covers. A
readout between the pulses of a pump train that is never switched off depends on this depletion as
well; we treat it in Sec.~\ref{sec:cw}.

\paragraph{What the estimates below rest on.} These failures do not enter the results of this paper
with equal weight, and we do not use the model beyond what the tests support. The statements of
Sec.~\ref{sec:theory}, and their confirmation by the model in Sec.~\ref{sec:trace}, concern the
readout by the probe and do not depend on how the hexadecapole was made: the ratio and the relative
phase of the signals on the two branches are the same at every pump power. The bound on the magnetic
field (Sec.~\ref{sec:bound}) depends on three quantities. The lifetime of the hexadecapole is
measured, and the model reproduces it. The constant rate of photons is the power that the probe
loses in the cell; it enters as its square root. The third is the amplitude at $4\fL$, and this
is where the model is wrong by a factor of up to 5.6. Here we use the measurement in place of the
model: in the model the amplitude of the fluorescence at $4\fL$ is the same multiple of the
amplitude of the optical rotation at $4\fL$ at every pump power, because the same probe reads the
same atoms (Sec.~\ref{sec:points}), so that the rotation measured in the cell calibrates the
fluorescence. Section~\ref{sec:compare} does this. 

Because the rotation alone does not say whether
the cell has a larger hexadecapole per atom than the model or more atoms that contribute, the result
is a range, 0.4 to 2.2\,nT/$\rtHz$ for an ideal detector, whose upper end is the uncorrected value of
the model. The bounds quoted in between are those of the model without this correction; the measured signals are larger than the model's, so that these bounds err on the high side. Three
results rest on the model's pumping alone and cannot be
corrected in this way: the gain from wider beams, the best length of the pump train, and the steady
state under continuous pumping. We give them as results of the model and say so where they appear.

\section{Predicted signals and magnetic-field sensitivity}\label{sec:results}
\subsection{The fluorescence signals on the two branches}\label{sec:trace}
\begin{figure*}[htbp]
\centering\includegraphics[width=\textwidth]{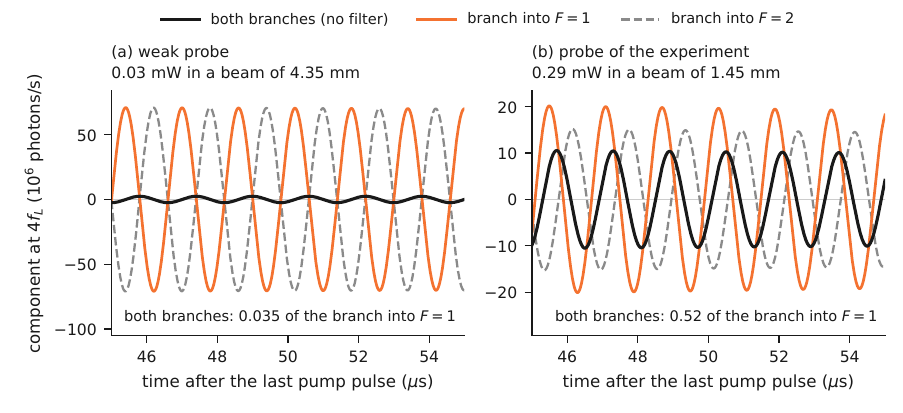}
\caption{Component at $4\fL$ of the fluorescence in the model, 45 to 55\,$\mu$s after the last pump
pulse: on the branch into $F=1$, on the branch into $F=2$ and in their sum, for the same polarizer
and $\eta=0.5\,\%$. Pump power 8.5\,mW, pump and probe on $F_g=2\to F'=2$, no phase-reversed pulses. (a) Probe of
0.03\,mW in a beam of 4.35\,mm (FWHM), three times as wide as in the experiment, with the pump beam
widened by the same factor; no field gradient. (b) The configuration of the experiment: probe of
0.29\,mW in a beam of 1.45\,mm. The vertical scales of the two panels differ. The amplitudes quoted
in the text are means over the interval from 5 to 95\,$\mu$s after the last pump pulse, of which the
figure shows the middle.}
\label{fig:trace}
\end{figure*}

Figure~\ref{fig:trace}(a) shows the result of Sec.~\ref{sec:theory} in the model. With a weak probe the
components at $4\fL$ on the two branches have equal amplitudes, 
$70.0\times10^6$ photons per second, and opposite phases ($178^\circ$ apart), and their sum retains
3.5\,\% of the amplitude of one branch. The constant rates on the two branches are in the ratio 4.9,
where the coefficients $c^0_0$ of Table~\ref{tab:coef} give 5.6. The difference is the alignment
along the field that the pump leaves, which does not precess and which $c^0_0$ does not contain.
The first-order coefficients reproduce the constant rates of the model on both branches and for
three orientations of the polarizer, six numbers, to within 0.6\,\% when the levels $|m|=0$, 1 and 2
of $F_g=2$ along the field are given the populations 0.16, 0.35 and 0.49 in place of 0.2, 0.4 and
0.4, and they then give the ratio 4.9.

The probe of the rotation experiment is not weak. At 0.29\,mW in a beam of 1.45\,mm its intensity on
the axis is 12\,mW/cm$^2$, 2.7 times the saturation intensity of the D$_1$ line for linearly polarized
light, 4.5\,mW/cm$^2$ \cite{Steck:Rb87}, and the two branches no longer
cancel (Fig.~\ref{fig:trace}(b)):
their components at $4\fL$ have amplitudes $19.6\times10^6$ and $14.8\times10^6$ photons per second and
are $149^\circ$ apart, and the sum retains 0.52 of the amplitude of the branch into $F=1$. The ratio
of the two amplitudes and this phase are set by the probe and not by the way in which the
hexadecapole was made: they are the same to within 0.2\,\% and $0.1^\circ$ at pump powers of 0.3, 1.2
and 8.5\,mW and with and without the field gradient. The
remainder in the sum is statement (i) of Sec.~\ref{sec:sumrule} at work. In every run in which we have compared
them, the relative modulation at $4\fL$ of the summed branches equals that of the probe's optical
depth to within 0.6\,\% ($9.21\times10^{-5}$ against $9.26\times10^{-5}$ in the configuration of the
experiment). Without a filter, the fluorescence at $4\fL$ is the modulation of the absorption, a
process of second order in the intensity of the probe; it comes with the shot noise of both branches. With the probe on
$F'=2$ the sum retains 0.52 of one branch at 0.29\,mW, 0.22 at 0.03\,mW, and 0.07 and 0.035 at
0.03\,mW in beams twice and three times as wide; with the probe on $F'=1$ the corresponding numbers
are 0.36, 0.15, 0.05 and 0.026.

On the branch into $F=1$ the component at $4\fL$ is nearly half the component at $2\fL$ (ratio
0.45 in the configuration of the experiment), whereas in the optical rotation of the same run the
ratio is 0.036. The reason is that of Sec.~\ref{sec:firstorder}: the fluorescence on one branch
contains the hexadecapole at first order in the intensity of the probe, on this branch with a
coefficient 1.5 times that of the quadrupole (Table~\ref{tab:coef}), whereas the optical rotation
contains it only at second order. Acosta \emph{et al.} \cite{Acosta:2008} expected that the
signal-to-noise ratio of the hexadecapole signal could be raised by detecting fluorescence in place
of optical rotation, citing Refs.~\cite{Ducloy:1973,Auzinsh:1986,Okunevich:2001}. The ratio of the two signals is not yet a
signal-to-noise ratio, however: the fluorescence delivers far fewer photons to a detector than the
probe beam delivers to a polarimeter, and Sec.~\ref{sec:compare} compares the two on the basis of
their noise.

The component at $2\fL$ does not add to the noise at $4\fL$. As a signal it is an oscillation at another
frequency and is separated from the component at $4\fL$ when the record is analyzed. It could add
noise only through the shot noise, which is determined by the rate of detected photons; the
component at $2\fL$ modulates this rate by only 0.2\,\% of its mean value, so that the shot noise
is that of the mean rate. A
sequence of phase-reversed pump pulses, which is used in rotation experiments to remove the signal
at $2\fL$ where it is some thirty times the signal at $4\fL$, is therefore not needed here; because
it also removes a part of the hexadecapole, it makes the bound of Sec.~\ref{sec:bound} worse by
9\,\%.

\subsection{The shot-noise limit}\label{sec:bound}
The component at $4\fL$, of amplitude $A(t)$, rides on a constant rate $R_{\rm DC}$. The shot noise of
a rate $R$ of detected photons has the one-sided spectral density $2R$. The field enters through the frequency of the
$\Delta m=4$ coherence, $\omega_4=2\pi\cdot4\fL$. With $\fL=\gamma B$ and $\gamma=7.0$\,Hz/nT for the level $F=2$ of $^{87}$Rb ($g_F=1/2$), $\omega_4=2\pi\cdot28\,\mathrm{Hz/nT}\cdot B$. The Cram\'er--Rao bound \cite{Kay:1993,Gemmel:2010} on
$\omega_4$ from one readout of length $\tau$, and the corresponding bound on the field for a cycle
that consists of the pump train of length $T_{\rm p}$ and the readout, are
\begin{equation}
\begin{aligned}
\sigma_{\omega}^{2}&=\frac{2R_{\rm DC}}{M_2-M_1^{2}/M_0},\quad
M_k=\int_0^{\tau}t^{k}A(t)^{2}\,dt,\\
\delta B&=\frac{\sigma_\omega}{2\pi\cdot28\,\mathrm{Hz/nT}}\,\sqrt{T_{\rm p}+\tau}\, .
\end{aligned}
\label{eq:crlb}
\end{equation}
Here $M_0$, $M_1$, and $M_2$ are the moments of the squared amplitude over the readout, given by the second expression with $k=0,1,2$: $M_0$ is the total squared signal, and $M_1/M_0$ is the mean time at which it arrives, so that $M_2-M_1^2/M_0$ is $M_0$ times the variance of that time. The phase of the oscillation at the start of the readout is not known in advance. It has to be fitted together with the frequency, as in the companion paper \cite{Mozers:prep}, and this is the origin of the term $M_1^2/M_0$. If the phase were known, this term would be absent and the bounds would be lower by a factor of about 1.45. We minimize $\delta B$ over $\tau$. For an exponential decay, $A(t)=A_0e^{-t/\tau_4}$ with the amplitude $A_0$ at the start of the readout and the lifetime $\tau_4$, and a long
readout, $\sigma_\omega^2\to16R_{\rm DC}/(A_0^2\tau_4^3)$, so that
\begin{equation}
\delta B\;\propto\;\Big[C_4\,\sqrt{R_{\rm DC}}\;\tau_4^{3/2}\Big]^{-1},\qquad C_4=A_0/R_{\rm DC}.
\label{eq:scaling}
\end{equation}
This form separates what follows from measured quantities from what is modeled. The rate $R_{\rm DC}$ is the constant rate of photons detected on the one branch that the filter passes: the power absorbed
from the probe, in photons per second, times the detected fraction $\eta$, times one half for the polarizer, times the share of the selected branch in the light of the detected polarization. This share depends on the axis of the polarizer and on the populations that the pump leaves; for the branch into $F=1$ and the polarizer parallel to the polarization of the probe it is 0.22 in the configuration of the experiment. Laser light scattered into the detector is not included in it and is considered in Sec.~\ref{sec:compare}. The lifetime $\tau_4$ is measured. The
model contributes the contrast $C_4$, which at first order in the intensity of the probe is the coefficient ratio
$|c^4_4|/c^0_0$ of Table~\ref{tab:coef} times the hexadecapole per atom, $|\rho^{44}|/\rho^{00}$. For
the optical rotation of the same run we use the same expression with the amplitude of the $4\fL$
rotation and the noise of the polarimeter measured in the experiment, 32\,nrad/$\rtHz$ in the rotation angle, in place of
$\sqrt{2R_{\rm DC}}$; this is the estimator of the companion paper \cite{Mozers:prep}, where the measured value for the
$4\fL$ rotation is 0.51\,nT/$\rtHz$ at a pump power of 8.2\,mW and a repetition time of 2.8\,ms.

In the configuration of the experiment without the phase-reversed pulses, which serve to suppress the quadrupole signal, the model gives, for the branch into $F=1$ with the polarizer
parallel to the polarization of the probe, an amplitude at $4\fL$ of $19\times10^6$ photons per second in the mean over 5 to 95\,$\mu$s after the last pump pulse ($24\times10^6$ at the start of the readout), $R_{\rm DC}=25\times10^9$ photons per second, a
contrast of $1.0\times10^{-3}$ ($0.8\times10^{-3}$ with the mean amplitude), $\tau_4=183\,\mu$s, an optimal readout of 0.53\,ms and
$\delta B=2.2$\,nT/$\rtHz$. The pump train lasts $T_{\rm p}=0.64$\,ms, so that the cycle is 1.17\,ms. The optical rotation of the same run gives 1.8\,nT/$\rtHz$. The bounds are computed from the full $A(t)$; the amplitudes quoted, here and in Table~\ref{tab:schemes}, are means over 5 to 95\,$\mu$s. They are taken from the envelope of the component at $4\fL$ and lie 1\,\% below the amplitudes of Sec.~\ref{sec:trace}, which come from a separate demodulation of the time trace. The optimum
is shallow and lies between 2.4 and 3.0 lifetimes in all runs but one; a readout of 1\,ms costs 11\,\%.
The exception is the last run of Sec.~\ref{sec:compare}, with a lifetime of 3.0\,ms, where the computed
window of 5\,ms ends before the optimum, at 1.7 lifetimes; its bound is therefore slightly too high.

The detector enters the bound through $\eta$ and through the axis of its polarizer, not through the
direction from which it looks. Of the two axes perpendicular to the field, the one parallel to the
polarization of the probe (Fig.~\ref{fig:scheme}(b)) is the better one when the probe is on $F'=2$:
the axis perpendicular to it gives 4.5\,nT/$\rtHz$ instead of 2.2\,nT/$\rtHz$, because there the constant rate
is 2.7 times higher and the amplitude at $4\fL$ is 20\,\% lower. With the probe on $F'=1$ the two axes
differ by 3\,\% (7.4 and 7.2\,nT/$\rtHz$ in scheme (d) of Sec.~\ref{sec:points}). We quote the lower of the two bounds
throughout.

\subsection{Choice of excitation and readout: operating points for magnetometry}\label{sec:points}

The numbers of this subsection are numbers of the model. Only one operating point, the one with the
conditions of the rotation experiment, has been tested against measurements (Sec.~\ref{sec:tests});
the other operating points differ from it in the
excited level, in the size of the beams or in the relaxation. We give them to show which choices
matter, and we return in Sec.~\ref{sec:compare} to what they allow us to say about a real experiment. Unless
stated otherwise, the pump power is 8.5\,mW, the probe power 0.29\,mW, the beams have the sizes of
the experiment (pump 1.36\,mm, probe 1.45\,mm, FWHM), no pump pulse is phase-reversed,
$\eta=0.5\,\%$, and the bound is that of Eq.~(\ref{eq:crlb}) for the detected branch with the readout
length optimized.

\paragraph{Excited level and detected branch.} With pump and probe on the same transition there are
the four schemes (a) to (d) of Sec.~\ref{sec:system} (Fig.~\ref{fig:scheme}(a) and Table~\ref{tab:schemes}). In each pair that shares the
excited level, the branch into $F=1$ gives the lower bound, 2.4 against 2.9\,nT/$\rtHz$ for $F'=2$
and 7.2 against 14\,nT/$\rtHz$ for $F'=1$. Each of these numbers is for the better of the two polarizer
axes, which is not the same for the two branches (Table~\ref{tab:schemes}). On the polarizer of scheme (a)
the branch into $F=2$ gives 5.9\,nT/$\rtHz$: its amplitude at $4\fL$ is 24\,\% smaller and its constant
rate 3.5 times higher. The branch into $F=1$ is the better one because its constant rate $R_{\rm DC}$,
which determines the shot noise, is lower
(Sec.~\ref{sec:onebranch}). It is also the branch that lies 6.8\,GHz from all laser light. Scheme (a)
is the configuration of the experiment with a filter in front of the detector, and it gives the
lowest bound of the four, three times below scheme (d). With two lasers, pumping on $F'=2$ and probing on $F'=1$ gives
2.9\,nT/$\rtHz$ and the reverse 5.0\,nT/$\rtHz$. The excited levels thus differ in the pumping and not in the detection, for which they are equivalent at first order (Sec.~\ref{sec:onebranch}): with the pump on $F'=2$ the amplitude at $4\fL$ differs by no more than 17\,\% between the two probe transitions (Table~\ref{tab:schemes}). Table~\ref{tab:schemes} was computed with 20 of the
200 pump pulses phase-reversed, which raises the bound of scheme (a) from 2.2 to 2.4\,nT/$\rtHz$.

\begin{table*}[htbp]\centering\small
\caption{The detection schemes in the model at a pump power of 8.5\,mW and a probe power of
0.29\,mW, with the beams and the relaxation of the experiment and with 20 of the 200 pump pulses
phase-reversed. $\bar A$: amplitude at
$4\fL$, mean over 5 to 95\,$\mu$s after the pump train; $R_{\rm DC}$: constant rate; both at the detector for $\eta=0.5\,\%$.
$\delta B$: bound of Eq.~(\ref{eq:crlb}). For each row the polarizer axis that gives
the lower bound is used: parallel to the polarization of the probe ($\parallel$) or perpendicular to it
and to the field ($\perp$).}
\label{tab:schemes}
\setlength{\tabcolsep}{4pt}
\begin{tabular}{@{}ccccccccc@{}}
\toprule
scheme & pump & probe & detected & pol. & 6.8\,GHz from & $\bar A$ & $R_{\rm DC}$ & $\delta B$\\
 & & & branch & & the lasers & ($10^6$\,s$^{-1}$) & ($10^9$\,s$^{-1}$) & (nT/$\rtHz$)\\
\midrule
(a) & $F'=2$ & $F'=2$ & $F'=2\to F=1$ & $\parallel$ & yes & 17.7 & 24.8 & 2.4\\
(b) & $F'=2$ & $F'=2$ & $F'=2\to F=2$ & $\perp$ & no  & 19.4 & 43.7 & 2.9\\
(c) & $F'=1$ & $F'=1$ & $F'=1\to F=2$ & $\parallel$ & no  & 7.1 & 136  & 14\\
(d) & $F'=1$ & $F'=1$ & $F'=1\to F=1$ & $\perp$ & yes & 6.5 & 29.3 & 7.2\\
\midrule
--  & $F'=2$ & $F'=1$ & $F'=1\to F=1$ & $\perp$ & yes & 16.0 & 28.9 & 2.9\\
--  & $F'=1$ & $F'=2$ & $F'=2\to F=1$ & $\parallel$ & yes & 8.5 & 25.1 & 5.0\\
\bottomrule
\end{tabular}
\end{table*}

\paragraph{Pump power.} In scheme (a) the bound is 9.7, 5.1 and
2.2\,nT/$\rtHz$ at pump powers of 0.3, 1.2 and 8.5\,mW. At all three powers the amplitude at $4\fL$
on the branch into $F=1$ is the same multiple of the $4\fL$ optical rotation of the same run,
$5.86\times10^6$ photons per second per microradian. The two readouts see the same atoms, so that an
error of the model in the creation of the hexadecapole enters both in the same way. We use this in
Sec.~\ref{sec:compare}.

\begin{figure*}[htbp]
\centering\includegraphics[width=\textwidth]{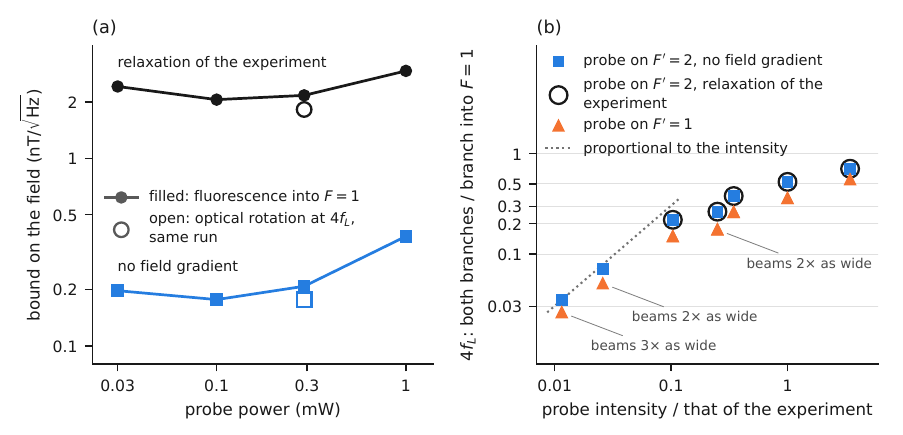}
\caption{Pump power 8.5\,mW, no phase-reversed pulses. (a) Scheme (a), pump and probe on
$F_g=2\to F'=2$: bound on the magnetic field against the probe power. Filled symbols: from the
fluorescence on the branch into $F=1$; open symbols: from the optical rotation at $4\fL$ in the same
run, shown at the probe power at which the noise of the polarimeter was measured. Circles: with the
relaxation of the experiment; squares: without the field gradient. (b) Component at $4\fL$ of both
branches summed, relative to that of the branch into $F=1$, against the intensity of the probe in
units of that of the experiment (0.29\,mW in a beam of 1.45\,mm); the
intensity and not the power is used because some of the runs have wider beams. Squares: probe on $F'=2$ without
the field gradient; open circles: probe on $F'=2$ with the relaxation of the experiment; triangles:
probe on $F'=1$, with and without the field gradient; the runs with wider beams are marked. Dotted:
proportionality to the intensity, drawn through the weakest point for the probe on $F'=2$.}
\label{fig:probe}
\end{figure*}

\paragraph{Probe power.} Figure~\ref{fig:probe}(a) shows the bound for scheme (a) against the probe
power. With the relaxation of the experiment it is 2.4, 2.1, 2.2 and 2.9\,nT/$\rtHz$ at 0.03, 0.1,
0.29 and 1.0\,mW. Without the field gradient (see below) it is 0.20, 0.18, 0.21 and
0.38\,nT/$\rtHz$: flat within 20\,\% from 0.03 to 0.29\,mW and twice as high at 1.0\,mW. A weaker
probe lengthens the lifetime of the hexadecapole, from 0.44\,ms at 1.0\,mW to 0.76\,ms at 0.03\,mW,
but in this cell it is mainly the walls and not the probe that limit the lifetime, and the loss of photons is not paid
back. Below 0.3\,mW the probe power is not a sensitive choice.

Figure~\ref{fig:probe}(b) shows how far the two branches cancel. For the probe on $F'=2$ the
component at $4\fL$ of the summed branches, relative to that of the branch into $F=1$, is 0.035 at
1.1\,\% of the probe intensity of the experiment, 0.22 at 10\,\%, 0.52 at the intensity of the
experiment and 0.71 at 3.4 times that intensity; for the probe on $F'=1$ it is 0.026, 0.15, 0.36 and
0.55. The two signals themselves grow with the pump power and with the lifetime of the
hexadecapole; their ratio does not. For a given excited level this ratio depends on the intensity of
the probe and on nothing else that we varied: runs with and without field gradient, with a narrow or
a wide pump beam, and at pump powers from 0.3 to 8.5\,mW give the same ratio within 0.01 at the same
intensity of the probe. With falling intensity the ratio falls more slowly than in proportion to it. The cancellation of
Eq.~(\ref{eq:cancel}) is exact at first order in the intensity of the probe, and the intensities at which the
fluorescence is strong enough to be useful are not in that regime: we estimate that an atom that is
resonant with the probe scatters several photons while it crosses the beam even at 1\,\% of the
intensity of the experiment (0.3 to 0.5 photons per microsecond during 10 to 20\,$\mu$s), so that
the probe pumps the atoms that it reads. At the probe intensity of the experiment the summed fluorescence
thus retains about half of the component at $4\fL$, so that the hexadecapole can be observed
without a filter, which simplifies the apparatus; the cost in sensitivity is given in
Sec.~\ref{sec:device}.

\begin{figure*}[htbp]
\centering\includegraphics[width=\textwidth]{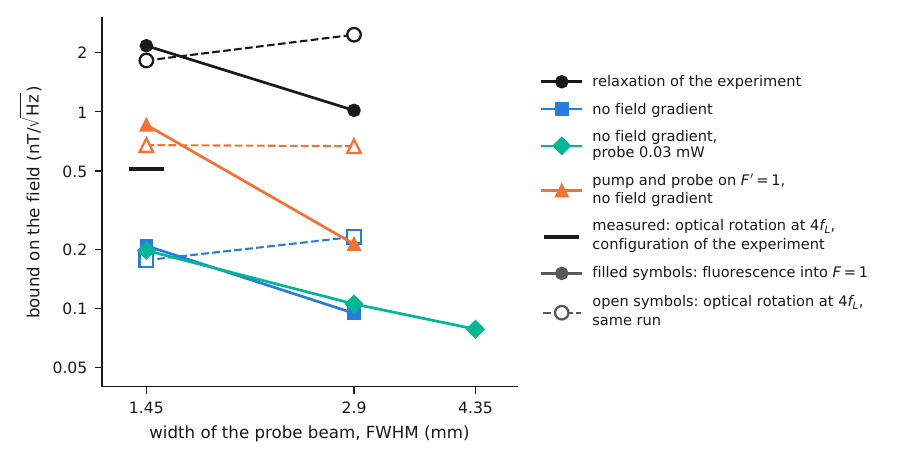}
\caption{Bound on the magnetic field against the width of the beams. Pump and probe are widened
together at fixed powers (pump 8.5\,mW; probe 0.29\,mW unless stated); the pump beam is 0.94 times as
wide as the probe beam. Filled symbols and solid lines: fluorescence on the branch into $F=1$; open
symbols and dashed lines: optical rotation at $4\fL$ in the same runs (not shown for the probe of 0.03\,mW, at which the noise of the polarimeter was not measured). Circles: scheme (a) with the
relaxation of the experiment; squares: scheme (a) without the field gradient; diamonds: the same with
a probe of 0.03\,mW; triangles: scheme (d) without the field gradient, with 20 of the 200 pump pulses
phase-reversed. Horizontal bar: the bound
measured in optical rotation in the configuration of the experiment (pump power 8.2\,mW, repetition
time 2.8\,ms).}
\label{fig:beam}
\end{figure*}

\paragraph{Beam size.} In Fig.~\ref{fig:beam} the pump and the probe beam are widened together at
fixed powers. In scheme (a) with the relaxation of the experiment, beams twice as wide lower the
bound from 2.2 to 1.0\,nT/$\rtHz$: the amplitude at $4\fL$ rises 2.3-fold, from 19 to
$45\times10^6$ photons per second, and the constant rate from 25 to $29\times10^9$. The optical
rotation of the same runs does not gain; its amplitude at $4\fL$ falls from 3.3 to 2.5\,$\mu$rad and
its bound rises from 1.8 to 2.5\,nT/$\rtHz$. Without the field gradient the bound falls from 0.21 to
0.094\,nT/$\rtHz$ for beams twice as wide, and with a probe of 0.03\,mW it is 0.20, 0.11 and
0.078\,nT/$\rtHz$ for beams one, two and three times as wide. When the probe beam alone is made
twice as wide, the bound without the field gradient is 0.15\,nT/$\rtHz$: of the factor of 2.2 between
narrow and wide beams, 1.4 comes from the wider probe beam and 1.6 from the wider pump beam. For pump
and probe on $F'=1$ without the field gradient the bound falls from 0.86 to 0.21\,nT/$\rtHz$; that
scheme gains more from wide beams and remains the worse one. These gains rest on the model's description of the pumping, which is the part that
fails the test of Table~\ref{tab:tests}, and nothing was measured with wider beams.

\paragraph{Field gradient.} In the experiment the lifetimes are set by the inhomogeneity of the
magnetic field over the cell. When that relaxation is removed, the lifetime of the hexadecapole in
the model rises from 0.18 to 0.62\,ms, where it is set by the interaction with the walls and
by the optical pumping by the probe, and the bound for scheme (a)
falls from 2.2 to 0.21\,nT/$\rtHz$. Of this factor of 10.4, Eq.~(\ref{eq:scaling}) gives
$(621/183)^{3/2}=6.2$ for the change of the lifetime alone. With
the longer lifetime the same 200 pulses leave an amplitude at $4\fL$ that is 2.4 times larger at the
start of the readout. In the mean over the first 95\,$\mu$s, which is the amplitude that we quote,
the factor is 2.8, because the signal with the shorter lifetime has decayed further within that
interval. The longer cycle (2.1 instead of 1.2\,ms) takes back a factor of 1.35, and the optimal
readout, which is 2.4 instead of 2.9 lifetimes long, a further 6\,\%:
$6.2\cdot2.4\cdot0.94/1.35=10.4$.

The gradient contributes a dephasing rate of
$1/(183\,\mu{\rm s})-1/(621\,\mu{\rm s})\approx3.9\times10^3$\,s$^{-1}$, which at 28\,Hz/nT
corresponds to a spread of the field of about 20\,nT over the cell. For the gradient to shorten the
lifetime of 0.62\,ms by less than 10\,\%, this spread has to stay below about 1\,nT, that is, the
gradient below 10 to 50\,nT/m for a cell of our size, depending on its direction. The gradient of
the Earth's field itself is far smaller: a dipole field of 50\,$\mu$T falls with height by
0.02\,nT/m. Away from buildings and power lines the gradient at the cell is therefore that of the
instrument and of its carrier. The field of a carrier is routinely characterized and corrected for in
airborne magnetometry \cite{Leliak:1961,Gnadt:2022}; whether its gradient over the cell can be held below
this limit has to be shown for a given design. The estimate takes the atoms as fixed in place; atoms that
cross the cell during the lifetime of the coherence average a part of the gradient, which relaxes the
requirement.

\paragraph{Pump train.} The best length of the pump train and its duty cycle depend directly on how
strongly one passage through the pump beam polarizes an atom, which is the part of the model that
the experiment contradicts (Sec.~\ref{sec:tests}). We therefore give no optimum. In the model the
hexadecapole is complete after about two lifetimes $\tau_4$ of pumping.

\subsection{A detection unit that can be built}\label{sec:device}
The bounds given so far are for $\eta=0.5\,\%$, a filter that passes the branch into $F=1$ completely
and the other branch not at all, and a detector without noise of its own. Here we replace these three
assumptions by one unit that can be built.

\paragraph{Choice of the atom.} The scheme needs an atom in whose ground state the level of highest
$F$ is $F=2$, so that the $\Delta m=4$ coherence connects the two extreme sublevels and its frequency is
exactly linear in the field and free of the heading error (Sec.~\ref{sec:intro}). Among the alkali atoms these are the ones with nuclear spin $I=3/2$; those used in quantum magnetometers are $^{23}$Na, $^{39}$K, $^{41}$K and
$^{87}$Rb \cite{Okunevich:2001}. Among them only $^{87}$Rb has a ground-state hyperfine splitting, 6.8\,GHz,
that is much larger than the Doppler width, 0.5\,GHz, so that the two branches of the fluorescence can be
separated; in $^{39}$K the splitting, 0.46\,GHz, is smaller than the Doppler width \cite{Okunevich:2001}. It is also the atom for which the other
isotope provides a filter. In $^{85}$Rb ($I=5/2$) the level of highest $F$ is $F=3$, where the
$\Delta m=4$ coherences do not connect the extreme sublevels and are subject to the nonlinear Zeeman effect.

\paragraph{Filter.} The filter has to separate two lines that are 6.8\,GHz apart in light that comes
from a line of 25\,mm length into a large solid angle. A plane etalon of the required resolution
accepts light only within about one milliradian of its axis and would pass less than $10^{-3}$ of
this light. An absorbing vapor has no such limit, and a cell with $^{85}$Rb was suggested as the filter by Okunevich \cite{Okunevich:2001}. The D$_1$ lines of $^{85}$Rb lie between the two
groups of lines of $^{87}$Rb, closer to those from $F_g=2$. A cell with isotopically enriched
$^{85}$Rb and nitrogen therefore absorbs the laser light and the branch into $F=2$ and transmits the
branch into $F=1$; the nitrogen broadens the lines and quenches the excited atoms
\cite{Hrycyshyn:1970,Lancor:2010}, so that only about 6\,\% of the absorbed light is emitted again. For a cell of 50\,mm length at 65\,$^\circ$C with
60\,Torr of nitrogen at that temperature and 0.5\,\% of $^{87}$Rb in the rubidium we compute, with the
broadening and the shift of the lines by nitrogen from Ref.~\cite{Kluttz:2013}, a
transmission of 0.80 for the branch
$F'=2\to F=1$, 0.011 for the branch $F'=2\to F=2$ and $5\times10^{-3}$ for the laser light. With this
filter the bound is 1.16 times that with the ideal filter. With the probe on $F'=1$ the detected
line lies 0.8\,GHz closer to the lines of $^{85}$Rb and the factor is 1.6 even with a filter cell re-optimized for that line (70\,$^\circ$C, 140\,Torr of
nitrogen), which adds to the
advantage of schemes (a) and (b). Without any filter the bound is 4.0 times that with the ideal
filter in the configuration of the experiment, and 8.6 times with beams twice as wide, where the two
branches cancel further. Since the bound falls as the inverse square root of the collected light, a
detector without a filter would have to collect 12 times as much fluorescence as one behind the
$^{85}$Rb filter to reach the same bound, and 55 times as much with beams twice as wide, for example
with that many more of the collection optics and detectors described below. These numbers count the
shot noise of the fluorescence only: without a filter the detector also receives the scattered laser
light, which adds its own shot noise.

\paragraph{Collection and detector.} A pair of lenses of aperture $f/1.5$ that images the central
25\,mm of the probe beam onto a detector of 10\,mm collects 0.88\,\% of the emitted photons. With the losses
of the optics (transmission 0.9), of the polarizer (0.9) and of the windows of the filter cell
(0.92), 0.65\,\% arrive in front of the detector, apart from the absorption in the filter; with it, these are
$2.7\times10^{10}$ photons per second or 7\,nW in
the configuration of the experiment. The image of the beam is a line of 10\,mm length, and the light
arrives at a numerical aperture of 0.8, so that a shorter detector takes only a part of it. A
photodiode with a transimpedance amplifier is fast enough for $4\fL=626$\,kHz, but 7\,nW are too
little light for it: at this frequency the noise of the amplifier, whose voltage noise acts on the
capacitance of the diode, is far above the shot noise of the light, and the bound is thirteen times
that of a detector without noise. A detector with internal gain is needed. A silicon avalanche photodiode of $10\times10$\,mm has an equivalent quantum efficiency of
0.17 to 0.25 when its excess noise and the noise of its amplifier are counted. The two ends
are two listed diodes with their data-sheet values at 800\,nm (quantum efficiency 0.80 and 0.90,
capacitance 270 and 100\,pF), an amplifier of 2.2\,nV/$\rtHz$ and an excess-noise index of 0.3 for
both. The index is assumed: neither data sheet gives it at this wavelength. For the diode of
the lower end, a type made for short wavelengths, it may be near 0.55, and then the equivalent
quantum efficiency is 0.07 and the bound 8.2\,nT/$\rtHz$. We call the lens pair, the polarizer,
the filter cell and such a photodiode \emph{one detection unit}. In the configuration of the
experiment it gives 4.4 to 5.3\,nT/$\rtHz$, 2.0 to 2.5 times the bound for $\eta=0.5\,\%$ and an
ideal filter, and the same factors apply to the other operating points of scheme (a). Several units around the cell lower the bound as the
square root of their number. Silicon photomultipliers with a detection efficiency of up to 38\,\% at
795\,nm are at present listed only with an area of 1\,mm$^2$; a row of ten along the image would
have an equivalent quantum efficiency of 0.36 and give 3.7\,nT/$\rtHz$.

\subsection{Continuous pumping with gated detection}\label{sec:cw}
\begin{figure*}[htbp]
\centering\includegraphics[width=\textwidth]{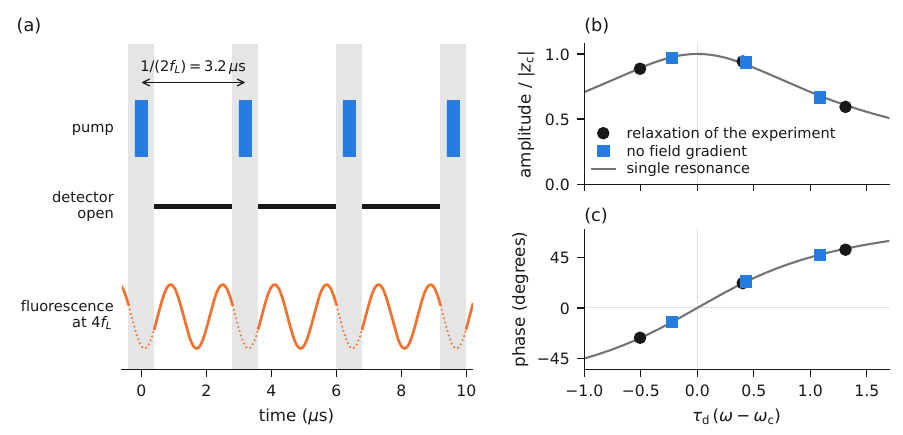}
\caption{Continuous pumping with gated detection. (a) The timing, to scale in time: the pump pulses
repeat at $2\fL$ and are never switched off; the detector is closed for 0.8\,$\mu$s around each pulse
(gray) and records the component at $4\fL$ of the fluorescence excited by the probe in between
(the curve is a sketch, not a result of the model). (b) Amplitude and (c) phase of that component
in the model at the end of a long pump train, scheme (a), pump power 8.5\,mW, probe power 0.29\,mW:
three repetition rates with the relaxation of the experiment (circles; twice the Larmor frequency
lies 0.25\,kHz below and 0.15 and 0.55\,kHz above the repetition rate) and three without the field
gradient (squares; 0.05\,kHz below, 0.05 and 0.15\,kHz above). Both are drawn in the variables of
Eq.~(\ref{eq:driven}), with $\tau_{\rm d}=181$ and 522\,$\mu$s; the line is that equation.}
\label{fig:cw}
\end{figure*}

In the cycle considered so far the pump train is switched off and the atoms precess freely during
the readout. Detection on the branch into $F=1$ permits a second mode, in which the pump train is
never switched off. The filter removes the scattered light of the pump, which acts on $F_g=2$. It
does not remove the fluorescence that the pump itself excites on the branch into $F=1$; but that
fluorescence is present only during the pump pulses, which fill one eighth of the period
$1/(2\fL)=3.2\,\mu$s. A detector that is gated off for 0.8\,$\mu$s around each pulse sees the
fluorescence excited by the probe during the remaining fraction $g=0.75$ of the time
(Fig.~\ref{fig:cw}(a)). The atoms are
then a driven oscillator. The amplitude and the phase of the component at $4\fL$, taken relative to
the pump train, depend on the difference between the repetition rate of the pump and $2\fL$, and the
field is read from the phase.

We have computed this mode for scheme (a) at a pump power of 8.5\,mW and a probe power of 0.29\,mW,
with pump trains of 400 pulses (relaxation of the experiment) and of 1000 pulses (no field
gradient) at three repetition rates each, and take the state at the end of the train for the steady
state. The computation is that of the pulsed cycle with a longer train: the model follows every
pulse, and the component at $4\fL$ is taken from the fluorescence directly after the last one. In
both cases the complex amplitude $z$ of the component at $4\fL$ follows a single resonance
(Fig.~\ref{fig:cw}(b) and (c)),
\begin{equation}
z(\omega)=\frac{z_{\rm c}}{1-i\,\tau_{\rm d}\,(\omega-\omega_{\rm c})},\qquad
\sigma_\omega^2=\frac{2R_{\rm DC}}{g\,|z_{\rm c}|^2\,\tau_{\rm d}^2},
\label{eq:driven}
\end{equation}
to within 1.4\,\%; here $z_{\rm c}$ is the amplitude at the center of the resonance, $\tau_{\rm d}$ the time constant that sets its width, $\omega$ is $2\pi$ times the difference between $4\fL$ and twice the
repetition rate, $\omega_{\rm c}$ is its value at the center of the resonance, and the second expression
is the bound on $\omega_4$ for a measurement of one second at the center of the resonance. The
resonance is as narrow as the free decay allows with the relaxation of the experiment
($\tau_{\rm d}=181\,\mu$s; $\tau_4=183\,\mu$s) and 19\,\% wider than that without the field gradient
(522 against 621\,$\mu$s). The bound is 0.33\,nT/$\rtHz$ with the relaxation of the experiment and
0.037\,nT/$\rtHz$ without the field gradient, 6.5 and 5.7 times below the bounds of the pulsed cycle
(2.2 and 0.21\,nT/$\rtHz$). The optical rotation of the same runs gains nearly the same factors, 6.3
and 5.5 (0.29 and 0.032\,nT/$\rtHz$), because the gain comes from measuring without interruption and
not from the way the atoms are read. Most of the gain is a matter of time. In the pulsed cycle the
atoms are not read during the pump train, and the signal decays during the readout: by
Eq.~(\ref{eq:crlb}) with a known phase, one readout carries as much information on the frequency as a
signal of constant amplitude $A_0$ whose phase changes by $\tau_4$ per unit of frequency would carry
in a time of about $\tau_4/4$, which is 43\,$\mu$s of a cycle of 1.17\,ms with the relaxation of the
experiment and 134\,$\mu$s of 2.15\,ms without the field gradient. Here the detector is open for the
fraction $g=0.75$ of the time, which gives factors of 4.5 and 3.5 in the bound. A further factor of
about 1.45 arises because the phase is here measured against the pump train, so that no phase has to
be fitted. What remains, factors of 1.0 and 1.1, reflects that the amplitude and the time constant of
the driven signal are not exactly those of the free decay.

Five reservations apply. First, with the relaxation of the experiment the model has not reached its
steady state after 400 pulses: from 200 to 400 pulses the amplitude at $4\fL$ falls by 13\,\% and the
constant rate by 3\,\%. An extrapolation from these two points with the time constant of the
walls, 0.81\,ms, gives 0.38 instead of 0.33\,nT/$\rtHz$. Second, this steady state depends on how the pump
depletes the atoms, which is where the model fails against the experiment (Sec.~\ref{sec:tests}): in the
experiment the fluorescence excited by the pump falls by 36--40\,\% within 200 pulses, in the model by
3\,\%. Third, we have not estimated the size of the fluorescence excited by the pump during the
pulses, nor the time that a detector needs to recover from it; a gate that is open half of the time
raises the bound by a factor of 1.22. Fourth, the repetition rate of the pump has to follow $2\fL$
to within the half width of the resonance, $1/(4\pi\tau_{\rm d})=0.44$\,kHz and 0.15\,kHz, which
corresponds to 31 and 11\,nT. A magnetometer of this kind therefore needs a loop that locks the
repetition rate to the atoms. Fifth, the gate repeats at $2\fL$ and therefore has a component at $4\fL$ of
its own. It converts a part of the constant rate, $0.32\,R_{\rm DC}$ for the gate considered here, and a
part of the component at $2\fL$ into oscillations at $4\fL$ with a fixed phase; the first of these is
several hundred times larger than the signal. They add no shot noise, but they have to be subtracted, and
fluctuations of the probe power then enter in proportion. A gate that is open for one period of $4\fL$,
half of the time, removes the contribution of the constant rate.

\subsection{The bound for our cell and the comparison with optical rotation}\label{sec:compare}
Table~\ref{tab:bounds} collects the bounds for our cell in scheme (a). The first row is the only one for which the
model has been compared with the experiment, and that comparison (Table~\ref{tab:tests}) decides how
the row is to be read. The measured optical rotation at $4\fL$ is 5.2 times the model's at a pump power
of 7.7\,mW, and in the model the fluorescence on the branch into $F=1$ is proportional to the
rotation at $4\fL$ (Sec.~\ref{sec:points}). If the larger measured rotation is a larger
hexadecapole in the atoms that the probe reads, the fluorescence at $4\fL$ is larger by the same
factor and the bound is $2.17/5.23=0.41$\,nT/$\rtHz$. If the cell instead has more atoms that
contribute, as its rotation at $2\fL$ suggests, which is 5.6 times the model's at
the same power, the constant rate rises with the signal and the bound is $2.17\cdot\sqrt{5.64}/5.23=0.98$\,nT/$\rtHz$. The
model's own value is the upper end. We therefore expect 0.4 to 2.2\,nT/$\rtHz$ for the fluorescence
of our cell as built with $\eta=0.5\,\%$ and an ideal filter, and 0.8 to 5.3\,nT/$\rtHz$ with one
detection unit. The same correction applied to the optical rotation gives $1.82/5.23=0.35$\,nT/$\rtHz$
for the model's cycle of 1.17\,ms, and 0.54\,nT/$\rtHz$ for the repetition time of 2.8\,ms of the
experiment, where 0.51\,nT/$\rtHz$ was measured at 8.2\,mW; we neglect the difference between the pump powers of 7.7, 8.2 and 8.5\,mW, over which the model's rotation at $4\fL$ changes by 4\,\%. The companion paper \cite{Mozers:prep} quotes its
projections for the optical rotation after this correction, with the measured amplitude in place of the
model's. Its value without the field gradient, 35\,pT/$\rtHz$, therefore corresponds to the
0.18\,nT/$\rtHz$ of Table~\ref{tab:bounds} divided by 5.2; the bounds from the model in
Table~\ref{tab:bounds} are given without the correction. This assumes that the ratio of the measured to
the modeled signal is the same without the gradient, which has not been tested. With an ideal filter the fluorescence is therefore 1.2
times above the optical rotation in the first reading and 2.8 times in the second, and with one detection
unit 2.4 to 7 times. Neither reading has been tested.

\begin{table*}[htbp]\centering\small
\caption{Shot-noise bounds on the magnetic field for our cell in scheme (a) of the model, from the
fluorescence on the branch into $F=1$ and from the optical rotation at $4\fL$ in the same run
(polarimeter noise 32\,nrad/$\rtHz$). Pump power 8.5\,mW, probe power 0.29\,mW, no phase-reversed
pulses. Ideal: $\eta=0.5\,\%$, ideal filter, detector without noise. One unit: the detection unit of
Sec.~\ref{sec:device}. The last two rows are for continuous pumping with gated detection
(Sec.~\ref{sec:cw}). The model has been compared with the experiment in the first configuration only.}
\label{tab:bounds}
\begin{tabular}{@{}p{6.7cm}p{1.2cm}p{1.9cm}p{4.2cm}@{}}
\toprule
configuration & \multicolumn{2}{l}{fluorescence (nT/$\rtHz$)} & optical rotation (nT/$\rtHz$)\\
 & ideal & one unit & \\
\midrule
cell as built, beams of the experiment & 2.2 & 4.4--5.3 & model 1.8; measured 0.51\\
the same with beams twice as wide & 1.0 & 2.1--2.5 & model 2.5\\
no field gradient, beams of the experiment & 0.21 & 0.42--0.51 & model 0.18\\
the same with beams twice as wide & 0.094 & 0.19--0.23 & model 0.23\\
\midrule
continuous pumping, cell as built & 0.33 & 0.68--0.83 & model 0.29\\
continuous pumping, no field gradient & 0.037 & 0.075--0.091 & model 0.032\\
\bottomrule
\end{tabular}
\end{table*}

Four statements follow. First, with the beams of the experiment the fluorescence comes close to the
optical rotation without beating it: with an ideal filter its bound is 1.2 times the model's bound from the rotation,
with and without field gradient, and 1.2 to 2.8 times when both are corrected with the measured rotation;
with one detection unit it is two to three times the model's bound from the rotation, and up to seven
times after the correction.
Second, the fluorescence gains over the rotation when the beams are wide: with beams twice as wide
the model's bound from the fluorescence is 2.4 times below its bound from the rotation with an ideal
filter, with and without field gradient, and with one detection unit it is 0.8 to 1.0 times the
bound from the rotation; this is a result of the model alone (Sec.~\ref{sec:points}). Third, the bound is set by the lifetime of the hexadecapole
through Eq.~(\ref{eq:scaling}), and without the field gradient the lifetime in our cell is set mainly by the
walls. With a wall relaxation six times slower, which we take from the decay time of 4.7\,ms reported by
Acosta \emph{et al.} \cite{Acosta:2008}, and a pump train of 1000 pulses, the same model gives 0.14\,nT/$\rtHz$ with our beams, where the probe of 0.29\,mW
limits the lifetime to 1.7\,ms, and 0.022\,nT/$\rtHz$ with
beams three times as wide and a probe of 0.03\,mW (optical rotation: 0.16 and 0.11\,nT/$\rtHz$).
Fourth, continuous pumping with gated detection lowers the bound about sixfold, for the
fluorescence and for the optical rotation alike. All bounds from the fluorescence scale as $\eta^{-1/2}$.

\paragraph{Noise above the shot noise.} The bounds above are shot-noise bounds. In our unshielded
apparatus the magnetic field at the cell moves by 2.2 to 3.5\,nT from one pump train to the next and
rises by 18 to 21\,nT/ms within a cycle of the mains, so that the noise of the field itself is far
above every bound of Table~\ref{tab:bounds}, for the fluorescence and for the optical rotation alike.
Three terms are specific to the fluorescence. The intensity noise of the probe multiplies the
constant rate and falls directly into the band at $4\fL$, where it has to be compared with the
contrast $C_4$ of about $10^{-3}$. The frequency noise of the probe is converted into intensity noise
of the fluorescence by the slope of the absorption profile. Laser light that is scattered into the
detector and passes the filter adds to $R_{\rm DC}$ without adding signal; the filter cell of
Sec.~\ref{sec:device} transmits $5\times10^{-3}$ of it.

\section{Conclusions}

Oscillations at $4\fL$ derived from the $\Delta m=4$ coherence are present in the fluorescence on the
$^{87}$Rb D$_1$ line at first order in the probe intensity, but for a weak probe they cancel
when the fluorescence into both ground-state hyperfine levels is summed (Sec.~\ref{sec:sumrule}).
The signal can be observed if a filter selects one of the two branches (Table~\ref{tab:coef}). When
the probe is not weak, about half of the $4\fL$ amplitude can be observed even without the filter,
at the cost of the shot noise of both branches. On the selected branch the component at $4\fL$ is
0.45 of the component at $2\fL$, against 0.036 in the optical rotation of the same run, as expected
for a signal of first order. On the D$_2$ line the total fluorescence does show the hexadecapole,
but the selected D$_1$ branch is better by a factor of nearly three in the hexadecapole signal
relative to the shot noise (Sec.~\ref{sec:d2}). The best magnetic-field sensitivity is obtained
with the pump and the probe tuned to the $F=2\to F'=2$ transition and observation of the
$F'=2\to F=1$ branch.

According to our model, fluorescence on the selected branch reads out the hexadecapole with a
sensitivity close to that of optical rotation, although only a small fraction of the fluorescence
is collected: with the beams of the experiment and an ideal filter the bound is 1.2 times that of
the rotation, and 1.2 to 2.8 times when both are corrected with the measured rotation
(Sec.~\ref{sec:compare}); with one realistic detection unit these factors are two to three and up to
seven (Table~\ref{tab:bounds}). The larger relative signal thus makes up for much of the loss of
photons. When the beams are widened at fixed power the fluorescence gains over the rotation: with beams twice as wide the model gives a bound 2.4 times below that of the rotation
with an ideal filter. This has not been tested by a measurement. The sensitivity improves about
tenfold when the field gradient, which dephases the atoms, is removed, and about sixfold with
continuous pumping and detection gated to the times between the
pulses; both gains apply to the optical rotation as well. In our laboratory the field varies by
about 20\,nT over the cell; away from buildings the gradient is that of the instrument and its
carrier, and the 10 to 50\,nT/m that the longer lifetime requires should be within reach. No fluorescence
was measured at $4\fL$ in this work: all fluorescence signals and bounds given here are predictions of a
model that was tested against the optical rotation in the same cell, and that reproduces its signals
only to within a factor of two to six in amplitude (Sec.~\ref{sec:tests}).

Fluorescence detection is therefore a viable alternative to optical rotation for reading out the
hexadecapole, and which of the two is preferable depends on the requirements of the experiment.
For magnetometry in the range of the Earth's field the interest of the signal at $4\fL$ is that its
frequency is proportional to the field at every orientation of the sensor, so that the heading error
caused by the nonlinear Zeeman effect is absent. Fluorescence detection delivers this signal with
little of the much larger signal at $2\fL$ beside it, and it needs neither a polarimeter nor access to
the transmitted probe beam; detection units can be added around the cell, and the bound falls as the
inverse square root of the light they collect. Its cost is the filter cell and the small fraction
of the fluorescence that reaches a detector. The sensitivity estimates given here, for pulsed and
continuous pumping and for an ideal and a realistic detection unit, allow the choice to be made for
a given design; the size of the beams and the relaxation in the cell matter most.

\begin{acknowledgments}
We acknowledge support from the Latvian Council of Science, project ``Novel approach to improving
accuracy and sensitivity of atomic Rb magnetometers'', Project No.~lzp-2023/1-0173. The University of
Latvia Foundation made possible the purchase of a Ti:sapphire laser that was used for supporting
experiments through a donation from MikroTik under the project ``Replacement of tuneable infrared
laser infrastructure'', project code~2332.
\end{acknowledgments}

\section*{Data availability}
The code of the numerical model, the analysis scripts, and the stored simulation results that support
the findings of this study are openly available on Zenodo \cite{Jermacane:zenodo}.

\section*{AI Use Disclosure}
The numerical model and the scripts that run and analyze the simulations were written, and the
simulations were run, with Claude Code (Anthropic; Claude Opus~5.5, Claude Fable~5.1, and Claude Fable~5.2) under
the direction of the authors. The same tool prepared the figures from the simulation results and
drafted substantial parts of Secs.~\ref{sec:theory}--\ref{sec:results}, which the authors revised. The
authors have reviewed this material and take full responsibility for the content of the paper.

\bibliography{references}

\end{document}